\pdfoutput=1

\documentclass[sigconf,nonacm,10pt]{acmart}
\usepackage{subcaption}
\usepackage{pifont}
\usepackage{soul}
\usepackage{hyperref}
\usepackage{enumitem}
\usepackage{xcolor}
\usepackage{colortbl}
\usepackage{makecell}
\usepackage{algorithm}
\usepackage{graphicx}
\usepackage{multirow}
\definecolor{myblue}{RGB}{79,173,234}

\AtBeginDocument{%
  }

\makeatletter
\patchcmd{\maketitle}{\if@ACM@nonacm}{%
  \footnotetextcopyrightpermission{\textsuperscript{$\ast$}Equal contribution. \textsuperscript{$\dagger$}Corresponding authors.}%
  \if@ACM@nonacm}{}{\PackageError{main}{maketitle patch failed}{}}
\makeatother

\newcommand{\sysname}{\textit{Stentricity}}

\newcommand{\squishlist}{\begin{itemize}[itemsep=0pt,parsep=0pt,topsep=1pt,partopsep=0pt,leftmargin=0em, itemindent=1em,labelwidth=1em,labelsep=0.5em]}
\newcommand{\squishend}{\end{itemize}}
\newcommand{\squishenum}{
  \begin{enumerate}[
    label=\textbf{(\arabic*)},
    wide=0pt,
    labelsep=0.5em,
    itemsep=0pt, parsep=0pt, topsep=1pt, partopsep=0pt,
    listparindent=0pt
  ]}

\newcommand{\squishsubenum}{%
  \begin{enumerate}[
    label=\textbf{(\alph*)},
    itemsep=1pt,parsep=2pt,topsep=0pt,partopsep=0pt,
    leftmargin=0pt,
    labelindent=0pt,
    itemindent=0pt,
    labelsep=0.5em,
    listparindent=0pt
  ]}

\newcommand{\squishenumend}{\end{enumerate}}

\newcommand{\ssquishlist}{%
  \begin{itemize}[
    label={},
    itemsep=1pt,parsep=2pt,topsep=3pt,partopsep=0pt,
    leftmargin=0pt,
    labelindent=0pt,
    itemindent=0pt,
    labelsep=0.5em,
    listparindent=0pt
  ]}

\newcommand{\ssquishsublist}{%
  \begin{itemize}[
    label={},
    itemsep=1pt,parsep=2pt,topsep=0pt,partopsep=0pt,
    leftmargin=0pt,
    labelindent=0pt,
    itemindent=0pt,
    labelsep=0.5em,
    listparindent=0pt
  ]}

\newcommand{\ssquishend}{\end{itemize}}
\setcitestyle{numbers,sort&compress}

\AtBeginDocument{%
  \setlength{\abovedisplayskip}{0pt plus 1pt minus 1pt}%
  \setlength{\belowdisplayskip}{0pt plus 1pt minus 1pt}%
  \setlength{\abovedisplayshortskip}{-2pt plus 1pt}%
  \setlength{\belowdisplayshortskip}{0pt plus 1pt}}
\makeatletter
\let\orig@startsection\@startsection
\renewcommand{\@startsection}[6]{%
  \ifnum#2<3
    \def\scaled@startsection{\orig@startsection{#1}{#2}{#3}{\glueexpr(#4)*11/20\relax}{\glueexpr(#5)*3/5\relax}{#6}}%
  \else
    \def\scaled@startsection{\orig@startsection{#1}{#2}{#3}{\glueexpr(#4)*1/2\relax}{#5}{#6}}%
  \fi
  \scaled@startsection}
\makeatother
\begin{document}
\title{{\sysname}: Wirelessly Networked Smart Stents}

\begin{abstract}
We present {\sysname}, a wireless, battery-free system that transforms stents into networked devices. While existing smart stents largely operate in isolation, our system uses the electrical conductivity of blood and tissue to connect stents across anatomical sites.

We design a low-power network stack that enables in-body communication between stents that could enable autonomous sensing and intervention. To retrieve data, a user touches the screen of a commodity smart device: the screen’s scanning signal travels through the body and wakes the stent via a low-power analog receiver, and the stent transmits its data back to the screen. The stents harvest energy wirelessly for charging through miniature, saddle-shaped inductive coils wrapped around them which tolerate the uncontrolled orientation of the stent after delivery. We develop a hybrid capacitor architecture that stores the harvested energy between charging sessions and supplies the peak current needed for frame transmission.

We evaluate our system in tissue-mimicking phantoms, ex-vivo tissues, and a rat cadaver. Our stent-to-stent link achieves 1~kbps in both phantoms and tissue, while readout to a tablet touchscreen achieves 60~bps. Our stent stores a full day of energy and charges up within 2 minutes at tissue depths of 8~cm. Finally, we demonstrate proof-of-concept applications for inter-stent channel sensing in a vascular phantom, using network frames to detect vessel occlusions and blood flow changes.
\end{abstract}



\author{Dongrak Choi$^{1,2}$, Siqi Zhang$^{1\ast}$, Mengning Li$^{1\ast}$, Xingru Chen$^{1\ast}$, Samuel Gershanok$^{1}$, Jaewon Jang$^{1}$, Hyun Jong Yang$^{2}$, Saewoong Bahk$^{3\dagger}$, Pulkit Grover$^{1}$, Justin Chan$^{1\dagger}$}
\affiliation{\institution{$^{1}$Carnegie Mellon University \quad $^{2}$Seoul National University \quad $^{3}$ETRI}\country{}}
\renewcommand{\shortauthors}{Choi et al.}

\begin{teaserfigure}
  \centering
  \includegraphics[keepaspectratio, width=0.96\linewidth]{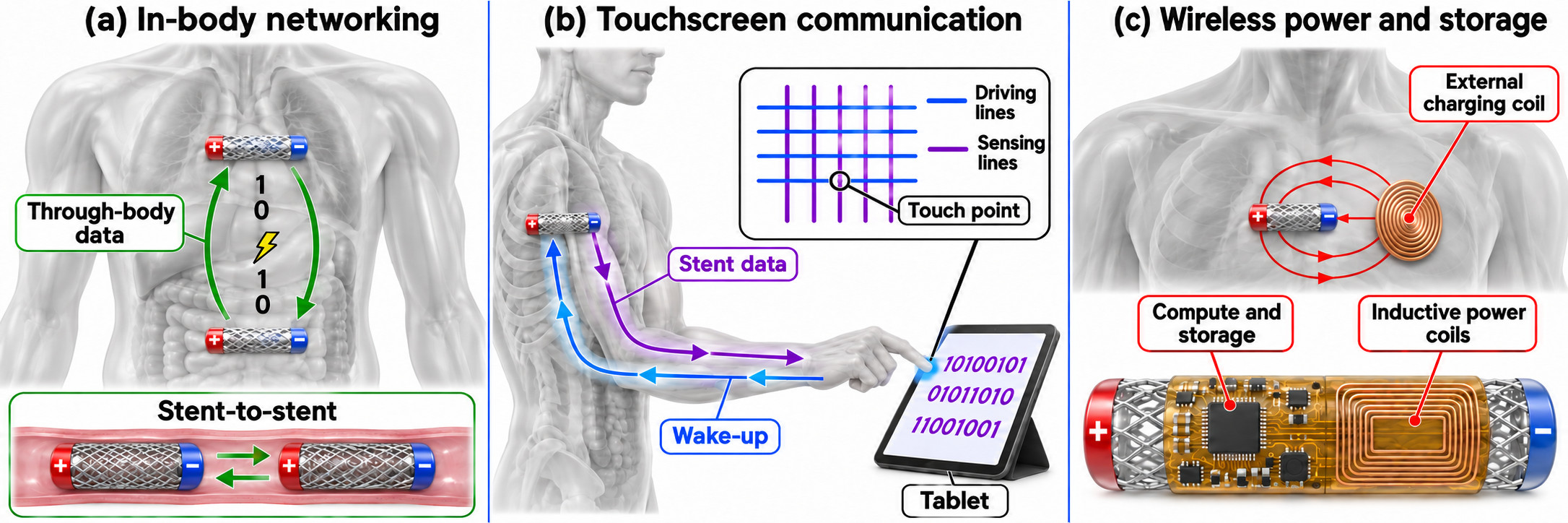}
  \caption{{\sysname} transforms stents into smart, battery-free devices that: (1) communicate galvanically within the body through blood and tissue, (2) send data to a tablet through finger contact with its capacitive touchscreen, and (3) harvest energy through an orientation-tolerant inductive coil, storing energy to support wake-up periods for data transmission. Stent size is for illustrative purposes only, and not drawn to scale.}
  \label{fig:fig1}
\end{teaserfigure}

\maketitle

\section{Introduction}

Stents are among the most widely implanted devices in medicine, and are routinely placed in millions of patients every year~\cite{giustino2022coronary}. They are most commonly used to reopen narrowed blood vessels~\cite{chen2018enabling, yeh2024paclitaxel}, but are also placed in the esophagus, airways, bile ducts, urinary tract, and even brain vessels~\cite{chen2026recent, yang2023comprehensive, bernasconi2023comprehensive, almufti2016flow}.

Although stents are traditionally passive mechanical structures, there is rich prior work~\cite{alfonso2014current, erdogan2022intravascular, siontis2015percutaneous} designing them as \textit{sensors} that measure blood flow~\cite{chen2018enabling}, detect blood clots~\cite{hoare2022predicting}, and record neural activity~\cite{oxley2016minimally}, and as \textit{actuators} that deliver drugs~\cite{son2015bioresorbable}, re-expand to reopen a narrowed vessel~\cite{ang2021nitinol}, and electrically stimulate surrounding tissue~\cite{zhang2023electronic}.

However, these systems largely treat each stent in isolation, where they are only able to make local observations at their own site. Given that 39\% of patients receiving coronary stents receive more than one in a single procedure~\cite{dehmer2012contemporary}, and it is not uncommon for stents to coexist with other implants such as defibrillators~\cite{moss2002prophylactic}, we ask \textit{"can we design an ``Internet of Stents'' with wireless networking capabilities?"}

\begin{figure}[t]
    \centering
    \includegraphics[width=\linewidth]{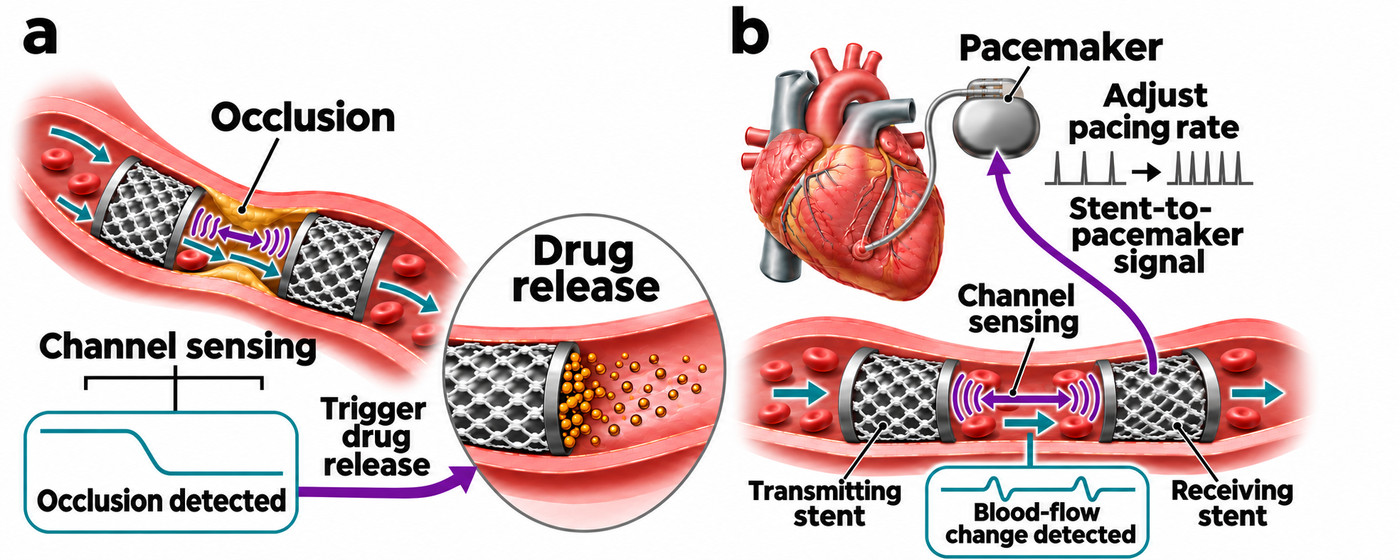}\\
    \caption{Applications enabled by networked smart stents. Inter-stent channel sensing could enable (a) drug delivery upon vessel occlusion and (b) stent-to-pacemaker signaling to adjust pacing in response to blood-flow changes. These can occur when the user is asleep.}
    \label{fig:apps}
\end{figure}

\noindent Such a network could enable several applications (Fig.~\ref{fig:apps}):
\squishlist
\item \textbf{Channel sensing with network frames.} The channel state information measured from each received frame could reveal changes in the intervening blood and tissue, such as vessel narrowing or changes in blood flow.
\item \textbf{Autonomous sensing and intervention.} While the user sleeps or goes about their day, a stent could act on sensed changes and trigger drug delivery at another site or signal a pacemaker to adjust its pacing.
\squishend

As a first step towards this vision, we present {\sysname}, a networked system of battery-free stents with three key capabilities (Fig.~\ref{fig:fig1}):

\squishenum
\item {\bf In-body stent networking.} Our design transforms the stent into a galvanic transceiver that communicates through the body's blood and tissue, which are electrically conductive. The challenge is that stents are often metallic conductors so transmitted current would circulate through the metal instead of entering the tissue. To address this challenge, we present a stent design that electrically isolates the electrodes from the stent body through insulated wire electrodes.

To conserve harvested energy, the stents spend most of their time asleep and wake occasionally to exchange information. However, clock drift between the stents makes scheduled communication a challenge. We address this with a clock-skew compensation algorithm that synchronizes the stents to a reference stent, and enables them to communicate in transmission slots assigned by stent ID without colliding.

\item {\bf Connecting stents to commodity touchscreens.} Communication between stents is only part of the problem: patients and clinicians also need a way to retrieve their data. While prior works~\cite{takahata2006micromachined, chow2009toward, park2016wireless, chen2018enabling, chen2026self} typically focus on dedicated external receivers, this limits monitoring to clinics, labs, or specialized environments.

Here, we show that the touchscreens on commodity smart devices such as tablets can enable communication to the stent over the same through-body link. Our key insight is that the screen's capacitive grid of driving and sensing lines can act as transmitters and receivers respectively~\cite{vu2012distinguishing}. To read data from the stents, the user simply places a finger on the screen. The stent transmits its data payload through the body and the finger to the touchscreen, which samples and demodulates the data stream.

But how does the stent know when a finger is on the screen, and when to transmit? Our idea is to use the touchscreen's own scanning signal as a wake-up trigger. A touchscreen detects touches by periodically scanning its surface with a small electrical drive signal. When a finger is on the screen, this signal travels along the reverse path, through the finger and the body to the stent. A low-power analog wake-up circuit detects sustained finger contact before transmitting, to avoid waking on incidental touches.

\item {\bf Wireless power delivery and storage.} Stents impose size and flexibility constraints that preclude batteries. Our design instead harvests power from an alternating magnetic field generated by an external transmitter coil, and stores it on the stent.

\textit{Orientation-tolerant inductive powering.} A key challenge is that inductive coupling depends strongly on the orientation between the transmitting and receiving coils, and can drop to nearly zero when they are oriented at right angles to each other. This is a problem because one cannot control the exact roll orientation of the stent upon delivery. To address this, we present a receiver design with multiple saddle-shaped coils wrapped around the stent at complementary angular orientations, which enables power harvesting across a broader range of deployment angles.

\textit{Whole-day operation from a single charge.} The stent must also store enough energy to last a full day between charging sessions, and supply the higher instantaneous current needed for transmission. We address this with a hybrid storage design: a miniature supercapacitor stores energy between charging sessions, and a small ceramic capacitor delivers the energy for each frame transmission.

\squishenumend

\noindent {\bf Evaluation strategy.}  We evaluate our system in three stages of increasing biological realism: \textit{(1) In-vitro benchtop testing.} We use tissue-mimicking phantoms, including an agar gut phantom and a saline-filled silicone vascular phantom. \textit{(2) Ex-vivo tissue testing.} We test in excised beef small intestine. \textit{(3) Whole-body cadaveric testing.} We test in an intact rat cadaver, with stents placed at anatomical sites such as the colon, neck, and near the heart. Our study is approved by the Institutional Animal Care and Use Committee at Carnegie Mellon University.

\begin{figure}[t]
    \centering
    \includegraphics[width=0.65\linewidth]{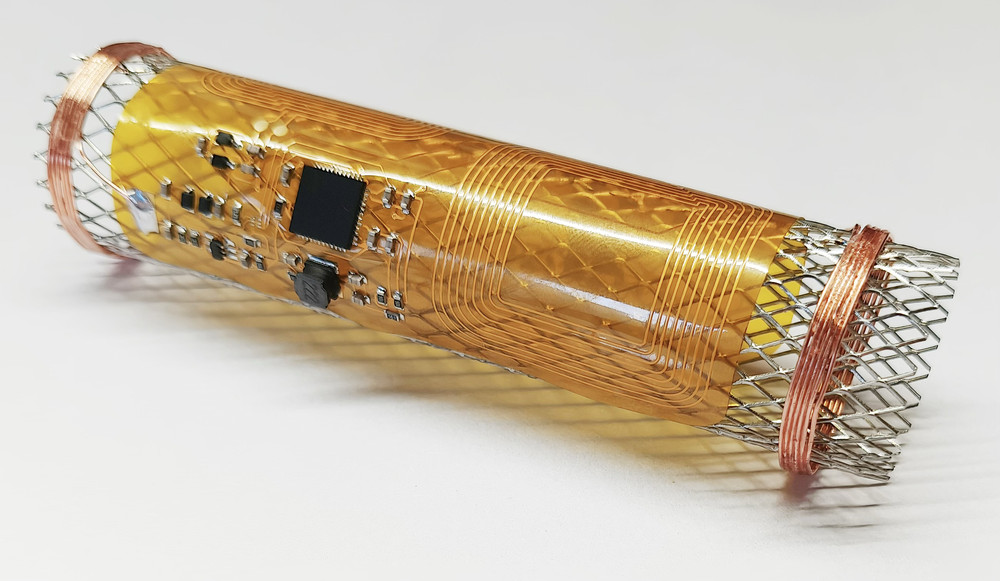}\\
    \includegraphics[width=\linewidth]{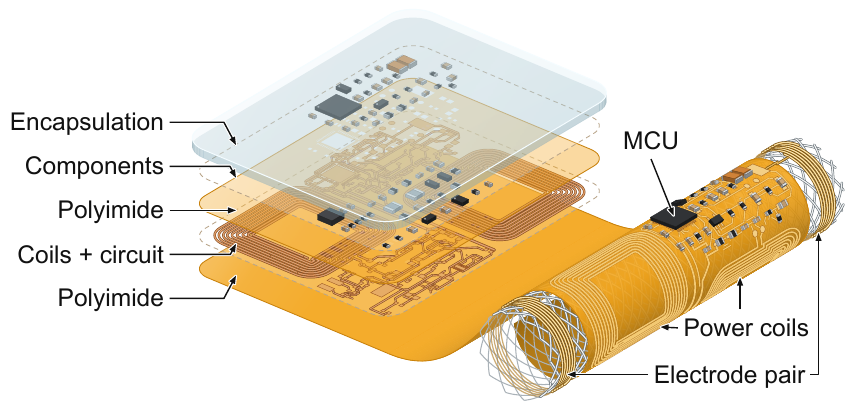}
    \caption{{\sysname} device prototype. (Top) Photograph of the fabricated device, with electronics on a flexible PCB, inductive coils for wireless power, and electrodes for communication. (Bottom) Exploded render of the design.}    %
    \label{fig:pcb}
\end{figure}

\noindent {\bf Contributions.} We introduce {\sysname}, which to the best of our knowledge, is the first system that brings networking to smart stents. Below we summarize our key results:
\squishlist
\item \textbf{Networking multiple stents.} We develop a network stack that enables multiple battery-free stents to share the body as a communication channel through synchronized wake-ups and scheduled transmissions. We demonstrate stent-to-stent links in-situ in a rat cadaver and in vascular and intestinal phantoms, with links achieving 1~kbps.
\item \textbf{Touchscreen readout.} We design a link that lets a commodity touchscreen wake a stent with a long press and decode its reply from the screen's capacitance values. We demonstrate readout at 60~bps from the chest, belly and ankle with a frame error rate lower than 2\%. The frame error rate stays below 3\% during walking and under interference.
\item \textbf{Wireless powering and energy storage.} We design an inductive charging system with two orthogonal receive coils that is tolerant to orientation misalignment across all roll angles. We also design a hybrid storage design with supercapacitors and ceramic capacitors. Our stent stores a full day of energy and charges wirelessly within 2~min at depths of up to 8~cm. In simulation, the RF exposure during charging is 30$\times$ below the safety limit.
\item \textbf{Miniaturized hardware prototype.} We implement our design on a flexible PCB prototype which conforms to the stent, integrating the communication circuitry, wireless power harvester, and energy storage (Fig.~\ref{fig:pcb}). Using off-the-shelf components, the prototype consumes 220~mJ per day. We also design and simulate an ASIC version of the stent in a 130~nm process, which reduces this by 5.8$\times$ to 38~mJ per day.
\squishend

\section{Stent electrode design}
\label{sec:design}

Stents are hollow cylindrical mesh structures, commonly fabricated from metals such as nitinol or cobalt-chromium~\cite{hanawa2009materials,beshchasna2020recent}, that support tubular organs from the inside. They vary in size, from small vascular stents as narrow as 2--4~mm in diameter and 1~cm in length~\cite{leone2022ultrathin}, to esophageal~\cite{yang2023comprehensive} and venous~\cite{barbati2024interventional} stents exceeding 20~mm in diameter, and long vascular and ureteral stents reaching 20--30~cm in length~\cite{salamaga2023three, bernasconi2023comprehensive}.

Our design uses galvanic communication for two reasons: {\bf (1)} It has clinical precedent in leadless pacemakers, which communicate with each other from inside the heart to synchronize pacing~\cite{UnknownUnknown-vz, doshi2025chronic, bereuter2018leadless}. {\bf (2)} It requires only a pair of electrodes in contact with tissue, which can be scaled to stents of different sizes.

\begin{figure*}[ht]
    \centering
    \includegraphics[width=\linewidth]{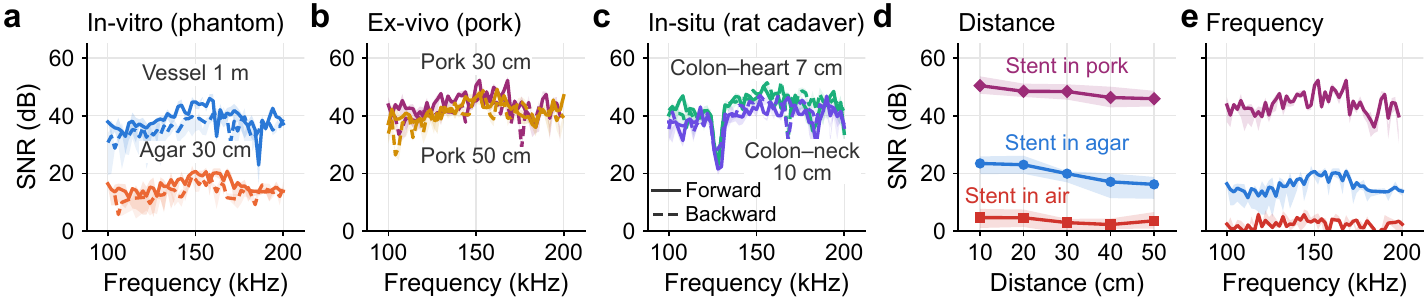}
    \caption{Channel characterization between stents in in-vitro phantoms, ex-vivo pork, and an in-situ rat cadaver. {\bf (a,b,c)} Signal-to-noise ratio at the receiver. The selected carrier frequency is 160~kHz, which lies at or near the SNR peak in every placement. {\bf (d,e)} Signal confinement, as SNR versus stent spacing (d) and versus frequency at 30~cm spacing (e): both stents in ex-vivo pork (magenta), both stents in the agar gut phantom (blue), and the transmitting stent lifted into air (red).}
    \label{fig:channel}
\end{figure*}

\begin{figure}[t]
  \centering
    \includegraphics[width=0.9\linewidth]{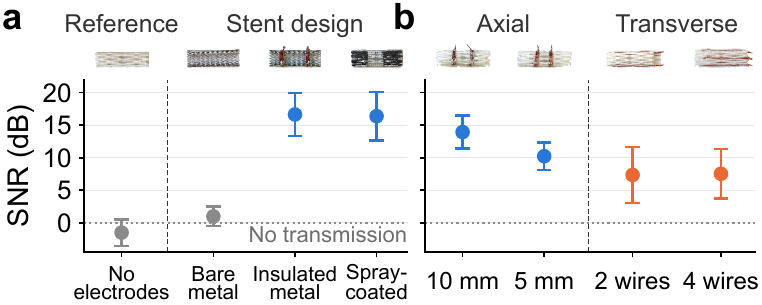}
    \caption{Characterization of stent designs. (a) SNR for a bare metal stent and for our two designs, relative to a reference with the same electrodes on a non-conductive tube. (b) SNR for axial and transverse electrode designs. Error bars show the standard deviation across 12 trials.}
  \label{fig:stenteval}
\end{figure}

However, turning the stent into a transceiver is challenging because the stent is itself a conductor. A naive design that places two electrodes at either end of a bare metal stent would create a short: the current would simply circulate through the low-resistance stent, and almost none of it would propagate into the surrounding tissue. We present two approaches to address this.

\squishenum
\item {\bf Insulated wire electrodes on metal stents.} We form each electrode from non-overlapping windings of 28~AWG enameled copper wire~\cite{bib:remington28awg}, knotted through the mesh. We sand the enamel off the outward-facing side only, so the exposed copper contacts tissue while the remaining insulation isolates the wire from the stent. We use copper for ease of fabrication; but it can be easily replaced with a biocompatible conductor such as stainless steel, platinum-iridium or gold.

\item {\bf Spray-coated electrodes on insulator stents.} A second approach is to manufacture the stent itself out of non-conductive material. Experimental 3D-printed stents are made from non-conductive, flexible, and biocompatible polymers such as PLA and TPU~\cite{bib:3dprint_stent1,bib:3dprint_stent2}. The electrodes can be embedded on the ends of the stent through a conductive spray paint~\cite{bib:nickel_mg841ar}.

\squishenumend

\noindent {\bf Comparison to a bare metal stent.} To verify that these designs prevent the short, we compare them against a bare metal stent, and against a reference with the same electrodes on a non-conductive tube.

Here we use a stent with diameter 6~mm and a length of 25~mm, with an electrode separation of 10~mm. Two of the stents are placed at a separation of 1~m inside a silicone tube with an inner diameter of 6~mm, which mimics a blood vessel. The transmitter sends a sine wave at 100~kHz. Galvanic links typically operate between 100~kHz and 1~MHz, where signals conduct well through blood and tissue~\cite{bib:seyedi,bib:tomlinson}. We transmit at a current of 1~mA, which is within ICNIRP safety guidelines and is commonly used by in-body systems~\cite{icnirp2020guidelines,wegmueller2009galvanic,banou2018beamforming}.

As shown in Fig.~\ref{fig:stenteval}a, the bare metal stent achieves an SNR of only 1.0~dB, close to the noise floor, which confirms that the stent shorts the two electrodes. In contrast, our insulated-wire and spray-coated designs achieve 16.6 and 16.4~dB respectively, an improvement of more than 15~dB.

\noindent {\bf Electrode placement.} We consider two ways of arranging the two electrodes on the stent (Fig.~\ref{fig:stenteval}b). In the axial arrangement, each electrode is wound around the circumference at one end of the stent. We vary the separation from 5 to 10~mm and find that the received voltage increases by 3.7~dB. In the transverse arrangement, the electrodes are threaded through the mesh along opposite sides of the stent, which gives a larger surface area but limits their separation to the stent's diameter. We find the received voltage is 6.5~dB lower than the axial arrangement at its maximum separation. Increasing the number of transverse wires from 2 to 4 leaves the received voltage essentially unchanged. This suggests that electrode separation dominates the received signal, so we adopt the axial arrangement.

\section{Channel characterization}

{\bf Setup.} We characterize the channel properties of our stent transceiver in in-vitro setups with a silicone blood vessel model and with an agar gut phantom, an ex-vivo setup with pork, and an in-situ cadaveric rat  (see Sec.~\ref{sec:setup}). In each phantom, we place two stents at a distance. We perform a frequency sweep at 2~kHz intervals in the 100~kHz--200~kHz band at a current level of 1~mA.

\noindent {\bf Channel response.} Fig.~\ref{fig:channel}a--c shows the signal-to-noise ratio (SNR) at the receiver, where noise is measured with the transmitter off. The SNR exceeds 11~dB over the entire band in all placements, which is sufficient for signal transmission at any carrier within this range. We select a carrier of 160~kHz, which provides an SNR of at least 20~dB in all placements and above 40~dB in real tissue (pork and rat cadaver). We note that the carrier frequency range of 100--200~kHz also coincides with the frequency band that can be sensed on commodity touchscreens (Sec.~\ref{sec:i2o}), so the same carrier frequency can also be used to communicate between the stent and smart devices. The response is also reciprocal which is expected as the body tissue is a passive, linear medium~\cite{bib:reciprocity1,bib:reciprocity2}.

\noindent {\bf Conduction through tissue.} We verify that in our setups the signal travels galvanically through the conductive medium, and not through radiation over the air. We test this in an agar gut phantom by placing the transmitting stent 3~cm deep inside the phantom and the receiving stent either at the same depth inside the phantom or in air. Fig.~\ref{fig:channel}d,e shows the SNR at the receiver in both conditions, at separations of 10--50~cm and a transmit current of 1~mA at our carrier frequency of 160~kHz. The receiver measures an SNR of 16--24~dB in the agar phantom and 46--50~dB in pork. However, when the transmitting stent is in air the receiver measures only 2 to 5~dB. This shows that the signal is largely confined to the conductive medium, and that both stents need to be in contact with it to communicate reliably.

\section{Communication between stents}
\label{sec:i2i}
\subsection{Physical Layer}
\noindent {\bf Modulation.} As the channel can introduce amplitude variations that affect received signal strength, we select a differential modulation. Specifically, we use differential binary phase-shift keying (DBPSK), which is the simplest modulation scheme that is robust to these variations. We encode each bit in the phase change between consecutive symbols.

\noindent {\bf Error Correction.} Our system protects the header, payload, and cyclic redundancy check (CRC) with a rate-1/2 convolutional code of constraint length $K=4$. For each information bit, the encoder generates two coded bits from the current and previous input bits. For decoding it performs soft-decision Viterbi decoding.

\subsection{Link Layer}

\subsubsection{Frame Structure.}
\label{sec:frame}

\begin{figure}[t]
    \centering
    \includegraphics[width=0.99\linewidth]{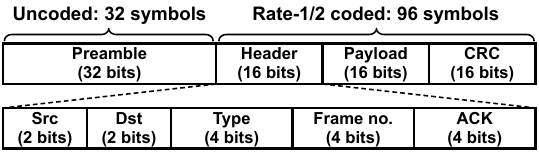}
    \caption{Frame structure.}
    \label{fig:frame}
\end{figure}
Fig.~\ref{fig:frame} shows the frame structure.
\textbf{Frame Detection and Synchronization.} Each transmission begins with an uncoded 32-symbol preamble known to all stents. The first 16 symbols alternate between the two phases, giving a phase transition at every symbol for detection and symbol timing. The remaining 16 symbols are a fixed sync word with a sharp autocorrelation peak.

\noindent \textbf{Coded header, payload, and CRC.} The coded portion carries 48 bits. The 16-bit header contains five fields: a 2-bit source address, a 2-bit destination address, a 4-bit frame type, a 4-bit frame number, and a 4-bit ACK field that acknowledges the frame number last received. The header is followed by a 16-bit payload, which accommodates short readings and commands, and a 16-bit CRC. The 48 bits are encoded with a rate-1/2 convolutional code ($K=4$) into 96 symbols, so each frame occupies 128 symbols. The convolutional code corrects bit errors, and the CRC detects any that remain.

   \subsubsection{Synchronization.}
\label{sec:sync}
To conserve harvested energy, each stent sleeps most of the time and wakes only briefly to communicate, which requires all stents to agree on when to wake. This agreement is challenging given that clocks drift.

We measure the clock drift between the two stents by exchanging frames and find the measured skew is 3.0~ppm, which translates to a drift of 0.26~s per day. We note that this skew remains nearly constant at 2.94--3.09~ppm over 30~min.
Given this stability, each stent learns the rate of its clock from the frames it receives and corrects for the drift between synchronizations. To absorb any residual error, each receiver opens its listening window with a 50~ms guard time around the expected slot.

\noindent {\bf Stents joining.} A stent that joins the network, or that has lost its clock after running out of energy, synchronizes during a charging session. During this session, the user performs the touchscreen readout procedure, which wakes every stent and causes each to transmit a frame in its assigned slot. The new stent synchronizes to the lowest-ID stent it hears and adopts its clock as the network time. If it hears no ID lower than its own, it acts as the reference, and the other stents synchronize to it.

\noindent {\bf Stents leaving.} A stent may leave the network if it runs out of energy or fails. If a non-reference stent leaves, its slot simply goes unused and the remaining stents are unaffected. If the reference is no longer heard, the stent with the next lowest ID becomes the reference by the same rule.

\subsubsection{Multiple Access}
\label{sec:mac}
As the stents already share a common clock, we use time-division multiple access (TDMA). Each stent takes turns transmitting only in its own slot, then listens. The turn taking is ordered by stent ID. This approach ensures that only one stent injects current into the body at a time, so the total current never exceeds safety limits.

\subsubsection{Retransmissions and Reliable Delivery.} Frames can be lost to channel errors or to interference. To recover from lost frames, we use automatic repeat request (ARQ) with a bounded number of retries, the standard approach in IEEE 802.15.4~\cite{bib:802154ieee} and Bluetooth Low Energy~\cite{bluetooth_core_spec}. In our design, acknowledgments are piggybacked on data frames and require no separate acknowledgment frame.

\section{Communicating with touchscreens}
\label{sec:i2o}

\begin{figure*}[t]
  \centering
  \includegraphics[width=\linewidth]{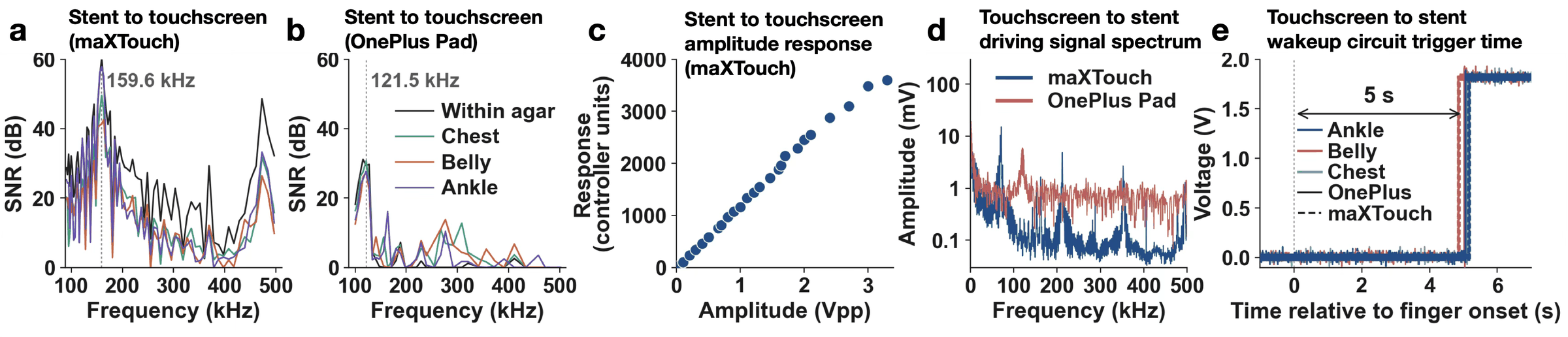}

  \caption{Characterization of the touchscreen link. (a--c) Uplink. (a,b) Frequency response of (a) the maXTouch touchscreen and (b) the OnePlus Pad in agar phantom and at three body sites. The frequency with highest SNR is marked. (c) Amplitude response of maXTouch screen in controller units. (d,e) Downlink. (d) Frequency spectrum of two touchscreens' driving signal. (e) Output of the wake-up detector when the user touches the screen, across three body sites and two devices. The detector is triggered reliably after 5\,s of continuous touch. }
  \label{fig:sweeps}
\end{figure*}

Here we describe how stents can communicate with external commodity smart devices. This is important because each stent records sensor measurements in its onboard memory between readouts, and patients and clinicians need a way to query this stored data on demand.

Our key idea is that the capacitive touchscreens present on practically all smart devices contain a grid of driving and sensing lines designed to detect finger touches, but which can also act as a transmitter and receiver respectively to communicate with the stent. This allows a user to read out the data from a stent simply by placing a finger on a smart device, without the need for a dedicated reader.

To design this link, we use the raw capacitance values measured by the touchscreen's controller. While prior capacitive systems~\cite{nguyen2016battery, vu2012distinguishing} rely on the touch and no-touch events reported in user space, in our setting, the stent's signal is limited to 1~mA and attenuated by the body, so it is too weak to trigger a touch event. However, these signals can still be captured by the raw capacitance map which detects small amplitude changes on top of the finger's baseline.

Here, we select two touchscreens: {\bf (1)} an ATMXT2952 evaluation kit touchscreen with a sampling rate of 125~Hz, and {\bf (2)} a rooted OnePlus Pad Tablet with a sampling rate of 7~Hz. These rates are the limits of what each controller exposes, not a fundamental limit of the sensor.

\subsection{Uplink connection to touchscreen}\label{sec:uplink}

\noindent {\bf Characterizing uplink frequency response.} The stent transmitter sends sine waves from 100 to 500~kHz in logarithmically spaced steps of 2.5\%, while we record the screen's raw capacitance values. These frequencies were selected as they are within the range of the screen's driving line frequency (Fig.~\ref{fig:sweeps}d, Sec.~\ref{sec:downlink}), as well as within the frequency range that is known to propagate well through the body~\cite{bib:seyedi,bib:tomlinson}.

We evaluate two setups: an in-vitro setup, where the stent is submerged in agar and coupled to the touchscreen with copper tape, and an on-body setup, where the stent is coupled to the skin through a gel electrode at different body sites. We plot the frequency response for the pixel exhibiting the highest SNR across these setups and using two tablets. Fig.~\ref{fig:sweeps}a,b shows that, for a given device, the frequency response is similar across channels and peaks at the same frequency ($\sim$159.6~kHz for the maXTouch, $\sim$121.5~kHz for the OnePlus Pad). This suggests that the channel itself does not introduce any appreciable frequency-dependent effects within this band.

\noindent\textbf{Coexistence with the driving signal.} Although the stent's carrier overlaps in frequency with the screen's driving signal, the driving signal does not interfere with decoding. As it contributes the same value in every scan, we remove it as a fixed baseline taken before the stent begins transmitting~\cite{droplex}.

\noindent {\bf Modulation.} As the stent's carrier is not synchronized to the touchscreen's clock, and the touchscreen has a low sampling rate, it is challenging to use phase-based modulation. We therefore use amplitude-shift keying with four levels (4-ASK), as the touchscreen's response increases steadily with the stent's transmit amplitude (Fig.~\ref{fig:sweeps}c). We find empirically that this is the highest order the touchscreen can reliably decode at our 1~mA transmit current. To evaluate different bit rates, we vary the symbol duration at the stent.

\noindent {\bf Frame design.} The uplink frame follows the stent-to-stent frame (Sec.~\ref{sec:frame}) with three changes. First, the preamble is shortened to 8 uncoded 4-ASK symbols: 4 alternating between the lowest and highest levels for detection and symbol timing, and 4 stepping through all levels to give the decoder a per-level amplitude reference, since the received amplitude varies with stent location and finger contact. Second, the header shrinks from 16 to 10 bits by dropping the destination address and ACK field, as the touchscreen is the only receiver. Third, the CRC is reduced to 8 bits.

\noindent {\bf Decoding algorithm.} The touchscreen decodes a frame in three steps. First, in each scan it locates the $6\times6$ patch of pixels under the finger and selects the pixel with the highest amplitude. Repeating this selection for every scan lets the decoder follow small movements of the finger. Second, it cross-correlates with the known preamble to locate the start of the frame. Third, it uses the preamble's four reference levels to set the decision thresholds, and the frame is passed to the Viterbi decoder.

\subsection{Downlink connection to stent}
\label{sec:downlink}

The goal of this downlink connection is for the stent to know when the user wants to read out data using an intentional touch event. The challenge is that ordinary screen interactions would also conduct the driving line signal through the body to the stent. This is undesirable as every touch would trigger an unintentional data readout and drain the harvested power on the stent. In our design, the user conveys this intent through a continuous long press of several seconds. This is then used as a wake-up cue or trigger for the stent to send the data payload on demand.

\begin{figure}[t]
  \centering
  \includegraphics[width=\linewidth]{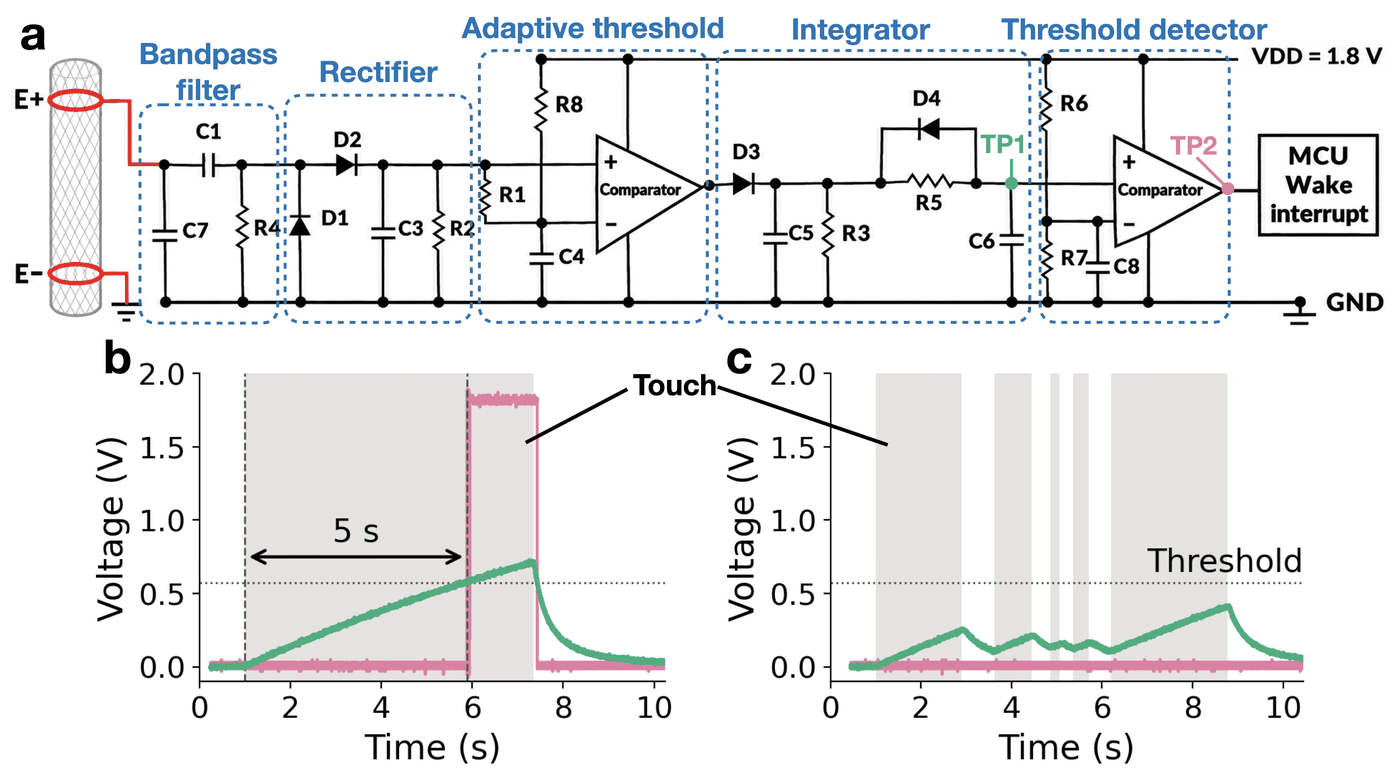}
  \caption{Low-power wake-up detector circuit. (a) Circuit diagram. (b) Detector triggered after 5 seconds of long press, but (c) would not be triggered by short incidental touches.}
  \label{fig:wakeup_circuit}
\end{figure}

\noindent {\bf Low-power wake-up detection at the stent.} To detect the touchscreen's signal on a low-power stent, using an ADC is undesirable as its power consumption is too high, while duty-cycling does not support on-demand data readout. In our design, we implement a low-power analog wake-up receiver that detects the touchscreen's driving signal and wakes the microcontroller only after a sustained long press. We configure the circuit so that a wakeup signal is triggered after approximately a 5~s press, but is not triggered by incidental taps (Fig.~\ref{fig:wakeup_circuit}). We also show the wake-up receiver is triggered when the transmitter is placed at three sites (chest, belly, and ankle) and using two screens (Fig.~\ref{fig:sweeps}e).

\subsection{Further discussion}

\noindent {\bf Reading out multiple stents.} As the driving signal conducts through the whole body, it would reach every stent at the same time. To keep their frames from colliding at the touchscreen, we reuse the TDMA scheme of the stent-to-stent link (Sec.~\ref{sec:mac}). As the stents' clocks are already synchronized (Sec.~\ref{sec:sync}), they transmit one at a time in slots ordered by stent ID.

\noindent {\bf Handling frame loss.} Frames can be lost or corrupted due to interrupted touches and channel variability. A conventional link would recover from channel errors with acknowledgments, but the touchscreen cannot send an acknowledgment to the stent. In our system, the tablet checks the CRC of each received frame and indicates on screen whether it was corrupted or decoded correctly. Once a frame is received correctly, the user lifts their finger and the stent stops transmitting. To avoid draining its stored energy, the stent transmits only if enough energy remains to sustain its always-on circuits until the next charging session.
\section{Powering the stents}
\label{sec:power}

\subsection{Daily energy budget}
\label{sec:store_energy}

\begin{table}[t]
  \footnotesize
  \centering
  \setlength{\tabcolsep}{3pt}
  \renewcommand{\arraystretch}{0.8}
  \setlength{\aboverulesep}{1pt}
  \setlength{\belowrulesep}{1.5pt}
  \caption{Power consumption of the stent. Shaded: always-on; unshaded: on-demand. }
  \label{tab:power}
\resizebox{\columnwidth}{!}{%
\begin{tabular}{llrrrrr}
    \toprule
    & & \multicolumn{3}{c}{Prototype} & \multicolumn{2}{c}{ASIC} \\
    \cmidrule(lr){3-5} \cmidrule(lr){6-7}
    State & Time/day & $I$ ($\mu$A) & $P$ ($\mu$W) & $E$ (mJ) & $P$ ($\mu$W) & $E$ (mJ) \\
    \midrule
    \rowcolor{gray!20} Deep sleep, clock on & 24\,h & {0.350} & {0.630} & {54.5} & {0.163} & {14.1} \\
    \rowcolor{gray!20} Wake-up receiver & 24\,h & {0.469} & {0.845} & {73.0} & {0.0212} & {1.83} \\
    \rowcolor{gray!20} Self-discharge & 24\,h & {0.367} & {1.04} & {90.0} & {0.231} & {20.0} \\
    Stent frame reception & {0.306\,s} & {724} & {2{,}370} & {0.725} & {198} & {0.0606} \\
    Stent frame transmission & {0.256\,s} & {801} & {2{,}620} & {0.672} & {1{,}910} & {0.490} \\
    Touchscreen frame transmission & {0.844\,s} & {572} & {1{,}870} & {1.58} & {1{,}760} & {1.48} \\
    \midrule
    Total & & &  & {220} &  & {38} \\
    \bottomrule
  \end{tabular}%
}

\end{table}
To design the powering system, we first profile the energy consumption of each operation using the off-the-shelf parts in our prototype.

\textit{Always-on operations} dominate the energy budget: the clock that keeps the stents synchronized, the wake-up receiver that listens for a touch, and capacitor self-discharge together draw 2.5\,$\mu$W, or 217\,mJ per day. \textit{On-demand operations}, which are scheduled communication between stents and touchscreen communication for data readout, consume only about 3.0\,mJ per day, about 1\% of the budget. We assume each communication operation occurs once per day, in line with our application scenarios. We budget stent frames at 500\,bps, where a 128-symbol frame lasts 0.256\,s; reception is 50\,ms longer because it includes the guard time (Sec.~\ref{sec:sync}). At 1\,kbps the frame is half as long, so this budget is conservative.In total, the stent consumes 220\,mJ per day.

The number of stent-to-stent transmissions and receptions grows with the size of the network, but these account for only 1.4\,mJ of the daily budget, so the always-on operations continue to dominate in larger networks.

\noindent\textbf{ASIC design.} Energy consumption and circuit size can be reduced further by integrating these circuits into a single application-specific integrated circuit (ASIC). We design and simulate an ASIC version of the stent node in the open-source SkyWater 130\,nm process~\cite{sky130}, and evaluate it at 37\,$^{\circ}$C. The ASIC reduces the daily energy consumption to 38\,mJ, a 5.8$\times$ reduction. Most of the saving comes from the always-on operations: the wake-up receiver's power falls by 40$\times$ and the sleep power by 3.9$\times$. The lower budget in turn reduces the required storage from nine supercapacitors to two, which shrinks the footprint and cuts self-discharge by 4.5$\times$.

\subsection{Hybrid energy storage}
\label{sec:hybrid}
Our energy storage design must meet two requirements based on Table~\ref{tab:power}: {\bf (1)} it should store enough harvested energy to operate for a full day, which is 220\,mJ, and {\bf (2)} it should supply enough instantaneous current to support communication. The peak current is 801\,$\mu$A, which we round up to 1\,mA.

The challenge is that capacitors small enough to fit within the confines of a stent typically cannot meet both requirements~\cite{avx_tps}. For instance, chip supercapacitors can hold a day's worth of energy, but have a maximum discharge current of only 10\,$\mu$A~\cite{seiko_cph3225a}, 100$\times$ below our requirement. Ceramic capacitors, in contrast, can supply the required current but store far less energy.

To address this challenge, we develop a hybrid storage design that combines a miniature supercapacitor bank, which meets our energy requirement, with a ceramic capacitor bank, which supplies the peak current needed for communication. The supercapacitor bank comprises nine 11\,mF capacitors in parallel. Each day, it is charged to $V_{max}$ = 3.1\,V and discharges to no lower than $V_{min}$ = 2.2\,V before the next charge. Between these two voltages it stores 236\,mJ, more than the stent consumes in a day (Table~\ref{tab:power}). Recharging this energy takes about 45\,s for a stent at a depth of 4\,cm (Sec.~\ref{sec:powerchar}). Appendix~\ref{app:storage} details how this configuration was selected.

\begin{figure}[t]
\centering
\includegraphics[width=\linewidth]{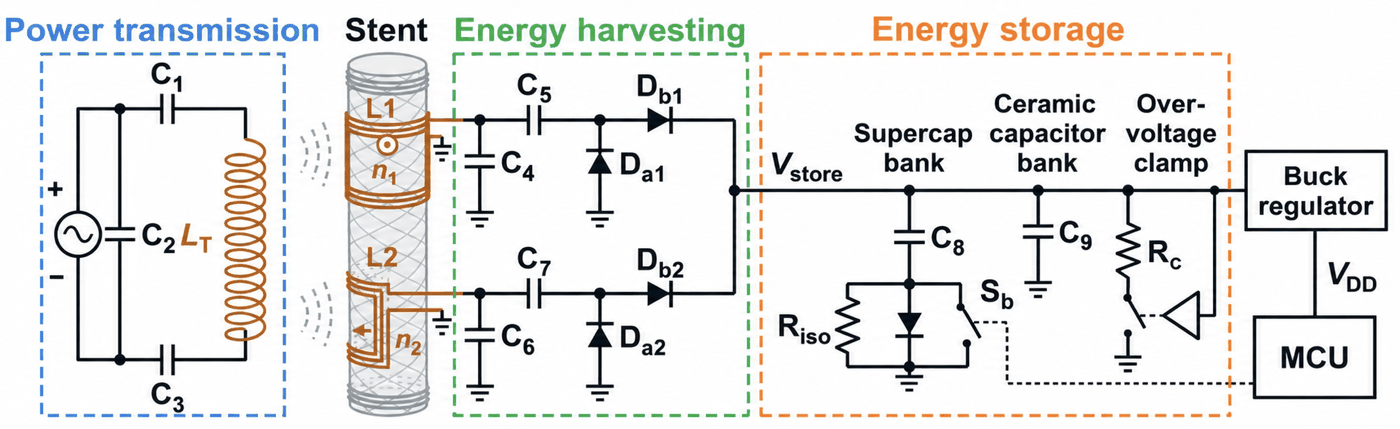}
    \caption{Circuit diagram of wireless power transmission, harvesting and storage system.}
    \label{fig:power-circuit}
\end{figure}

\subsection{Wireless power transmission}
\label{sec:wpt}

Our system charges each stent by magnetic induction from an external transmitter coil held over the stent sites (Fig.~\ref{fig:power-circuit}).

\noindent \textbf{Rationale for induction.} Induction is a common method for battery-free implants such as cochlear implants, because it can reach stents deep inside tissue. While the touchscreen's scanning signal offers a potentially attractive charging opportunity~\cite{nguyen2016battery}, it only delivers about 0.9\,$\mu$W even at direct contact, which would take 74\,hours to meet the daily charging requirement.

\noindent\textbf{Transmitter design.} Our transmitter coil is made from 6 turns of 16\,AWG copper wire wound at a radius of 6\,cm. In order to maximize the current which is proportional to the magnetic field strength of the transmitter coil, we use two capacitors $C_1$ and $C_3$ in series with the coil to cancel out its high reactance. A shunt capacitor $C_2$ matches the tuned coil to the 50\,$\Omega$ output of the source. In our setup, $C_1 = C_3 = 47$\,pF and $C_2 = 220$\,pF. The source is a waveform generator set to 20\,V$_{pp}$, which delivers at most 250\,mW.

We set the transmission frequency to 6.78\,MHz , which is in the industrial, scientific and medical (ISM) band, and has been adopted to power implants such as heart pumps~\cite{tang2017segmented, campi2021coil}.

\noindent\textbf{Receiver design.} To ensure that our receive coil is resonant at 6.78\,MHz, we measure its inductance $L$ with a VNA, to be 4.08~$\mu$H, and compute the tuning capacitance $C = \frac{1}{(2\pi f)^2 L}$, and set capacitor $C_4$ and $C_6$ to be 135~pF. The induced signal is then rectified by a voltage doubler built from Schottky diodes, which provides about twice the output voltage of a bridge rectifier with half the diodes.

To ensure that our receiver is tolerant to different orientations, we placed two saddle coils on the stent. The coils are offset by $90^\circ$ in roll, so that at least one always sees $1/\sqrt{2}$ or more of the peak voltage.

\noindent\textbf{Coil placement feedback.} Given that stents are within the body and their location is not visible to the user, a key design decision is how the user is able to know where to position the transmitter coil, given that harvested power is sensitive to precise placement in induction systems. In our design, the stent reports its charging rate to the transmitter through load modulation, which detunes the receive coil using a transistor, which costs only 1\,mJ per session. An LED on the transmitter then tells the user when the coil is in a good position and when the stent is fully charged.

\begin{figure}[t]
  \centering
  \includegraphics[width=\linewidth]{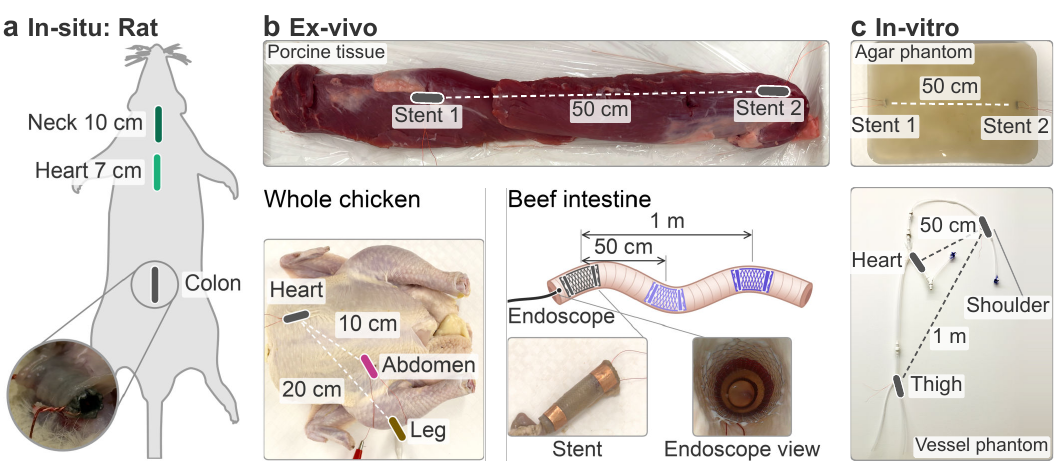}
  \caption{(a) In-situ: rat cadaver. (b) Ex-vivo: porcine tissue, whole chicken, and beef small intestine with an endoscope-delivered stent. (c) In-vitro: saline-filled vascular phantom and NaCl-doped agar gut phantom. }
  \label{fig:setups}
\end{figure}

\section{Evaluation}
\subsection{Experimental setups}
\label{sec:setup}

\begin{figure*}[ht]
    \centering
    \includegraphics[width=\linewidth]{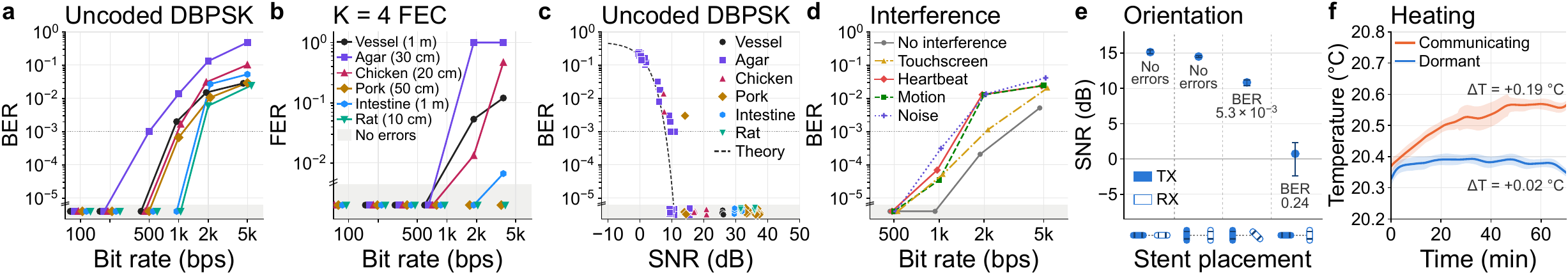}
    \caption{Stent-to-stent communication results. (a) Bitrate vs. uncoded BER and (b) bitrate vs. FER at the farthest spacing in each medium. (c) BER vs. SNR at 500 bps across all recordings. (d) Effect of interference. (e) Effect of stent orientation. (f) Temperature rise during thermal stress testing.}
    \label{fig:i2i_eval}
\end{figure*}

We evaluated our system across a variety of different phantoms and tissues using the MSP430FR5969 microcontroller.

\squishlist
\item {\bf Rat cadaver.} Stents at the neck, heart, and colon (Fig.~\ref{fig:setups}a). Rat tissue was obtained from euthanized animals under approval of the Institutional Animal Care and Use Committee (IACUC) at Carnegie Mellon University (protocol IPROTO202600000020). No live animal procedures were performed as part of this work.

\item {\bf Ex-vivo tissue.} A whole chicken, with stents placed at the heart, abdomen, and leg; excised beef small intestine, with the stent delivered by endoscope; and raw pork, with two stents inserted 10--50~cm apart (Fig.~\ref{fig:setups}b).

\item {\bf Gut phantom.} Agar (2.5\%) set in 0.9\% NaCl solution~\cite{bib:agar}, to match the conductivity of tissue~\cite{bennett2011nacl} (Fig.~\ref{fig:setups}c).

\item {\bf Vascular phantom.} Saline-filled (0.9\% NaCl) silicone tubes reproducing the arterial path from the aortic root to the right arm and leg, plus one coronary branch (Fig.~\ref{fig:setups}c), with diameters and lengths matching an average adult male~\cite{bib:vessel_system}.
\squishend

\subsection{Stent-to-Stent Link}
We first evaluate a single link between two stent nodes in each medium (Fig.~\ref{fig:i2i_eval}). One node transmits a known bit sequence and the other receives it, while the bit rate is swept from 100~bps to 10~kbps, once without coding and once with forward error correction. We report the bit error rate (BER) of the uncoded link and the frame error rate (FER) of the coded link, counting a frame as an error when it is missed or fails its CRC.

\noindent {\bf Bit and frame error rates.}
Fig.~\ref{fig:i2i_eval}a,b show the error rates at the farthest stent separation measured in each medium: 1~m in the vessel phantom and the beef intestine, 50~cm in pork, 30~cm in agar, 20~cm in the chicken, and 10~cm between the colon and the neck in the rat. Without coding, all six media are error-free up to 200~bps and stay at or below $10^{-3}$ at 500~bps, as shown in Fig.~\ref{fig:i2i_eval}a. Pork, intestine, and the rat stay below $10^{-3}$ up to 1~kbps. From 2~kbps on, the BER exceeds $10^{-3}$ in every medium, reaching 0.6--13\% at 2~kbps.

Fig.~\ref{fig:i2i_eval}b applies the rate-1/2 convolutional code with constraint length $K=4$ and reports the FER. The code corrects these errors: at 2~kbps no medium loses a frame, although the uncoded BER at the same symbol rate is up to 13\%. Pork and the rat remain free of frame errors up to 10~kbps, where their uncoded BER is about 9\%, and the intestine's FER is only 0.7\%. The vessel, chicken, and agar start losing frames at 5~kbps, with FERs of 5.3\%, 1.3\%, and 100\%, respectively.

\noindent {\bf SNR vs. BER.} Fig.~\ref{fig:i2i_eval}c plots the BER of segments recorded at 500~bps in every medium and placement against the measured symbol SNR, together with the theoretical DBPSK curve. The measurements follow the theory within about 2~dB, and the BER stays at or below $10^{-3}$ from 10~dB on, except for one segment in pork at 14~dB. The in-situ rat links operate at 31--36~dB and the vessel and intestine links at 26--32~dB, more than 17~dB above the 7.9~dB that DBPSK needs for a BER of $10^{-3}$.

\noindent {\bf Robustness to interference.} Fig.~\ref{fig:i2i_eval}d repeats the uncoded measurement on the pork phantom with the stents 30~cm apart under four disturbances: a pump emulating the heartbeat, bulk motion in which the tissue is shaken and moved throughout the recording, power-line interference, and a concurrent touchscreen driving signal from another hand. To emulate interference from mains-powered equipment, we inject 50--60~Hz noise covering both mains frequencies into the phantom as a current of about 0.65~$\mu$A rms through separate electrodes. At 500~bps no condition produces a single bit error, and at 1~kbps the BER stays at or below $3.1\times10^{-4}$, these bitrates are sufficient for our system.

\noindent {\bf Stent orientation.} Fig.~\ref{fig:i2i_eval}e compares four placements of two stents in the agar phantom at 200~bps: coaxial, side by side, side by side with one stent tilted by 45$^\circ$, and coaxial with one stent turned perpendicular. The two parallel placements give nearly the same SNR (15.1 and 14.5~dB) and no errors. The 45$^\circ$ tilt costs 3.6~dB (BER $5.3\times10^{-3}$). Only the perpendicular placement loses the link (0.7~dB, BER 0.24).

We note that this nulling behavior is inherent to galvanic links, but could potentially be resolved in a future design~\cite{quast2018, doshi2025chronic} that combines mutually orthogonal axial and transverse electrode pairs to provide orientation diversity (Sec.~\ref{sec:design}), which we leave to future work.

\noindent {\bf Thermal stress testing.} To validate that our system adheres to the ISO~14708-1 thermal safety limits for implants, which allow the temperature rise of the surrounding tissue to be at most 2~$^{\circ}$C~\cite{iso14708}, we perform a thermal stress test in which a stent transmits continuously at 1~mA for 70~min in ex-vivo porcine tissue, with a dormant stent placed 10~cm away as a control and a thermistor next to each (Fig.~\ref{fig:i2i_eval}f).

The transmitting stent warms up and levels off at 0.19~$^{\circ}$C after about 45~min, which is far below the thermal limit. The dormant stent has no appreciable temperature rise. We note that this test is far harsher than actual operation, where a stent transmits a single frame of at most 1.28~s (at 100~bps) in its slot and then stays silent for the rest of the day.

\subsection{Touchscreen communication link}
To investigate communication performance we conduct experiments with the transmitter at different locations: submerged in an agar-based tissue phantom at a depth of 5~cm, as well as at  different body locations where stents can be implanted, including the chest, belly, and ankle, corresponding to approximate lengths to the finger of 0.8, 1.5, and 2~m, respectively. We test bitrates of 30, 60, and 90~bps by changing the symbol rate on the microcontroller.

\begin{figure}[t]
    \centering
    \includegraphics[width=\linewidth]{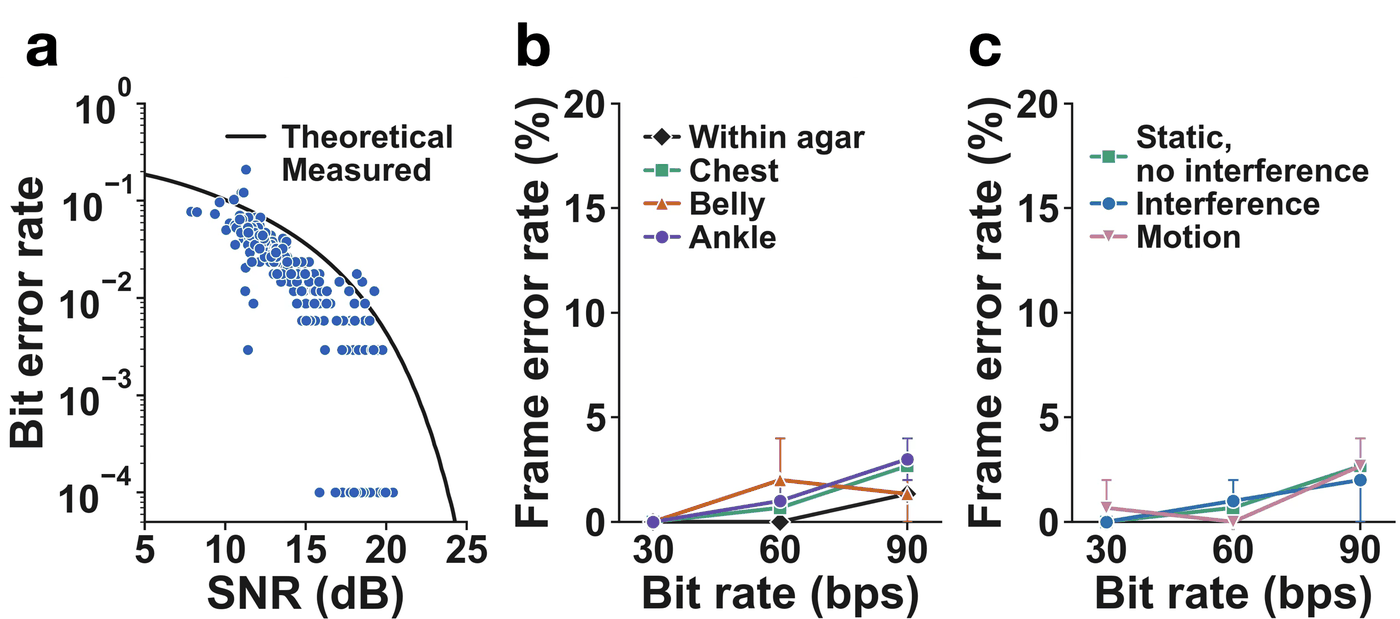}
\caption{Stent to touchscreen communication results.
(a)~Uncoded BER against SNR across all experiments. Blocks without any bit error are drawn at $10^{-4}$.
(b)~FER for different set-ups: within agar, chest, belly and ankle.
(c)~Effect of interference and motion on FER.}
    \label{fig:maxtouch_eval}
\end{figure}

\noindent {\bf SNR vs. BER.} Fig.~\ref{fig:maxtouch_eval}a plots the uncoded BER vs. SNR across all tested locations and bit rates. We estimate the SNR as $10\log_{10}(|Hx|_2^2/|y-Hx|_2^2)$, where $x$ and $y$ are the transmitted and measured symbol amplitudes and $H$ is the estimated channel. The measured BER follows the theoretical trend.

\noindent {\bf Effect of stent location.} Fig.~\ref{fig:maxtouch_eval}b compares the FER across locations and bitrates. The agar phantom stays at or below 1.3\,\% for all data rates. For all other locations on the body, the link had a 0\% FER at 30~bps, and increased to on average 2.3\% at 90~bps.

\noindent {\bf Effect of motion and interference.} We evaluate the effect of body motion during walking, and electrical interference when the subject places their other hand on a smartphone which transmits an interfering driving line signal. Our results in Fig.~\ref{fig:maxtouch_eval}c show that during motion FER ranged from 0 to 2.7\,\%, and 0 to 2.0\% during interference. This is comparable to the FER during the static measurement scenario.

\subsection{Multiple access}
\begin{figure}[t]
    \centering
    \includegraphics[width=\linewidth]{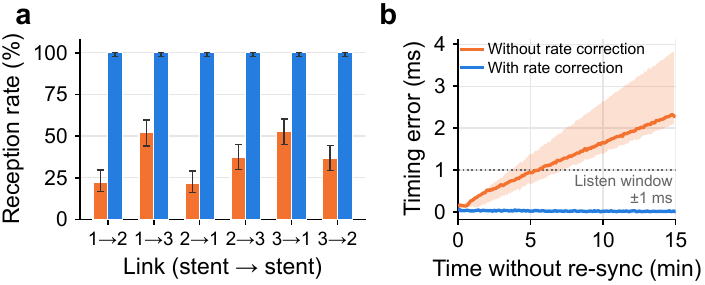}
    \caption{Multiple access between stents with and without correcting for clock drift in ex-vivo porcine. {\bf (a)} Reception rate per stent link. {\bf (b)} Timing error.}
    \label{fig:network_eval}
\end{figure}

\begin{figure}[t]
\centering
\includegraphics[width=0.8\linewidth]{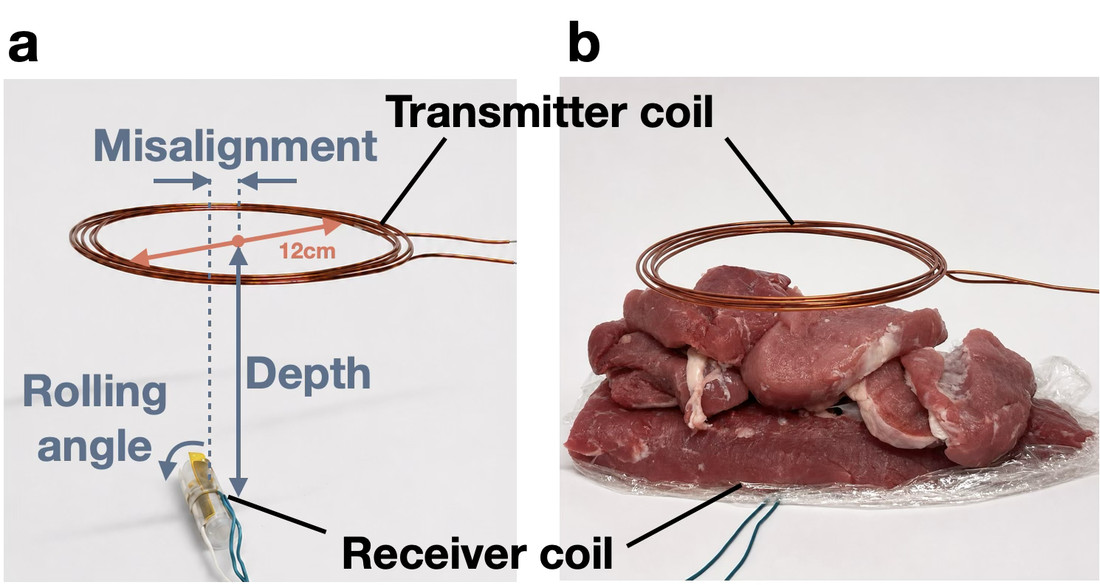}
    \caption{Wireless power transfer experimental setup on benchtop and ex-vivo.}
    \label{fig:power-setup}
\end{figure}
\begin{figure*}[htbp]
  \centering
  \includegraphics[width=\textwidth]{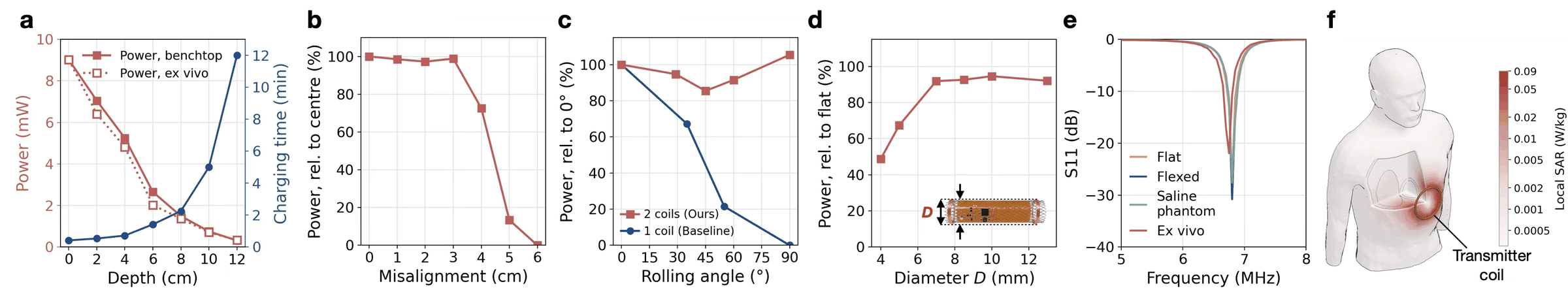}
  \caption{Wireless power transfer evaluation. (a) Harvested power and charging time against stent depth. (b) Effect of lateral misalignment of the receive coil with the axis of the transmit coil. (c) Effect of rolling angle of the stent, with one and with two saddle coils. (d) Effect of stent size (coil flexing) with receive coil wrapped around stents of diameter $D$. (e) Reflection coefficient of the receive coil, referenced to its resistance at resonance. (f) Simulated local SAR with the transmit coil on the chest.}
  \label{fig:powerchar}
\end{figure*}

We place three stents in ex-vivo porcine tissue and let them take turns sending frames for 15~min. To stress the clock correction, we shrink the listening window from the 50~ms guard time (Sec.~\ref{sec:sync}) to 1~ms, so that a frame is received only if the two clocks agree to within 1~ms.

Fig.~\ref{fig:network_eval}a shows that without clock rate correction each link receives only a quarter to half of its frames. This relation is symmetric for any given stent pair as they share the same two clocks. In contrast after applying our clock rate correction algorithm, every link receives all of its frames.

Fig.~\ref{fig:network_eval}b shows that without clock rate correction, the timing error increases over time reaching about 2.2~ms after 15~min. However, after clock correction, the timing error is close to zero. When extrapolating this relationship over the course of a day, we expect that after clock correction, they would be within 5~ms of each other.

\subsection{Wireless power transfer}\label{sec:powerchar}

Fig.~\ref{fig:power-setup} shows our experimental setup for wireless power transfer on the benchtop and ex-vivo through pork tissue. We report the harvested power when fully charged at 3.1\,V.

\noindent\textbf{Effect of stent depth.}
Stents lie at different depths under the skin: about 1--3\,cm in peripheral vessels such as the femoral and carotid arteries~\cite{zambetti2025diameter, kim2026clinical}, 4--7\,cm for coronary stents~\cite{ho2014wireless, thompson2023risk}, and 5--10\,cm in the digestive tract~\cite{chiurazzi2021small}. Here we characterize the charging power and charging time for a daily recharge of our stent. Fig.~\ref{fig:powerchar}a shows that for deeper stents, the harvested power decreases, and charging time increases. The figure shows that for stents less than 8~cm deep, the charging time is only around 2~min. Through ex-vivo tissue, the stent on average still harvests 92\% of the power it receives through air.

\noindent\textbf{Effect of lateral misalignment.} Fig.~\ref{fig:powerchar}b shows that power transfer is largely unaffected when the transmit and receive coils are laterally misaligned by up to 3~cm. Beyond this point it drops off steeply at 4~cm, and no power is delivered at 6~cm, which corresponds to the radius of the transmit coil. As such, larger coils would result in a greater tolerance to misalignment.

\noindent\textbf{Effect of roll angle.} Fig.~\ref{fig:powerchar}c shows the power as the stent rotates about its roll axis. The figure shows that in a baseline design with a single wireless receiver coil, power steeply diminishes to a null as the coil rotates to an angle perpendicular to the transmit coil. In contrast, our orientation-tolerant two-coil design maintains power delivery between 85 and 105\% of its 0$^\circ$ value across all roll angles.

\noindent\textbf{Effect of coil flexing.} Fig.~\ref{fig:powerchar}d shows the effect of coil flexing on received power. To do this, we wrapped the coil around stents of different diameters. The smaller the stent, the greater the amount of flexion. We plot received power relative to when the stent is laid out flat on the table. The plot shows that the stent's received power is approximately 93\% when wrapped around stents between diameters 7 to 12~mm. However, this drops off to about 49\% at a diameter of 4~mm. We note this is an extreme test. In reality, antenna designs would be custom made for stents of different diameters to avoid excessively negative effects of flexing.

\noindent\textbf{Resonance stability.} We measure the reflection coefficient (S11) of our receive coil with a NanoVNA-H vector network analyzer when the stent is flat, flexed around a 12~mm diameter stent placed in air and in a saline phantom and ex-vivo tissue. Fig.~\ref{fig:powerchar}e shows that the resonance is essentially unchanged across these conditions.

\noindent\textbf{Wireless charging safety.} To assess the safety of our wireless charging system against RF exposure safety limits~\cite{icnirp2020guidelines}, we ran a finite difference simulation where we placed the transmit coil in contact with the chest of a human body model with skin, fat, muscle, lung and heart tissue (Fig.~\ref{fig:powerchar}f). The peak specific absorption rate (SAR) averaged over 1\,g of tissue is  0.065\,W/kg, 3\% of the 2\,W/kg local exposure limit for the general public. The whole-body average SAR is 0.46\,mW/kg, 0.6\% of the corresponding 80\,mW/kg limit.

\section{Sensing applications}
\label{sec:apps}
\begin{figure}[t]
  \centering
    \includegraphics[width=\linewidth]{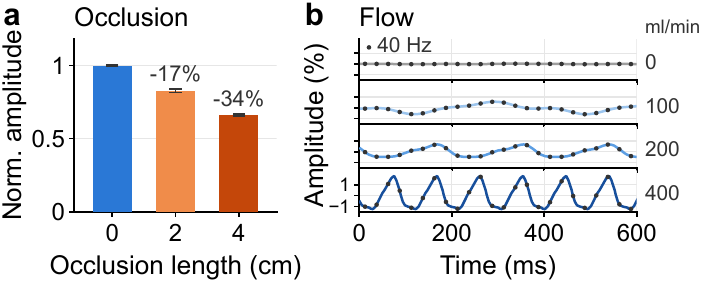}
    \caption{Inter-stent channel sensing in a vessel phantom. (a) Received amplitude versus occlusion length. (b) Change in received signal for different flow rates. Dots indicated sampled sensed at 40~Hz, the maximum rate our system can support during wireless charging.}
  \label{fig:apps_sensing}
\end{figure}

We demonstrate two applications of inter-stent channel sensing, in which the stents use the channel state information from the data frames they already exchange to sense the blood and tissue between them.

\noindent \textbf{Closed-loop treatment of restenosis.} Restenosis, in which tissue regrows inside the stent and narrows the vessel, often goes unnoticed for months until it limits blood flow~\cite{alfonso2014current}. We evaluate if tissue growth between the stents would also attenuate the communication link between them.

To test this, we place two stents 50~cm apart in a saline-filled silicone tube and insert pork tissue of increasing length between them to mimic tissue regrowth. Fig.~\ref{fig:apps_sensing}a shows that the received amplitude drops by 17\% with a 2~cm tissue plug and by 34\% with a 4~cm plug. Because the channel between the stents is reciprocal, this attenuation is the same regardless of which stent transmits.

As restenosis develops over weeks to months, a measurement per day is enough to track it. Upon detecting such a drop, one stent could command another to release an antiproliferative drug \cite{son2015bioresorbable}.

\noindent \textbf{Blood-flow sensing for adaptive pacing.} We can also sense more often to capture biosignals that vary at faster rates. During wireless charging, our system can send packets continuously at 5~kbps, which lets a stent sample the link at 40~Hz. We evaluate whether this sampling rate suffices to detect changes in blood flow. To emulate this in a benchtop test, we pump saline through the vessel phantom with a peristaltic pump at 100, 200, and 400~ml/min. Fig.~\ref{fig:apps_sensing}b shows that the received signal stays flat with the pump off and follows a distinct pattern at each speed. A random forest trained on recordings of each condition for 20~s classifies the flow condition correctly in 100\% of these windows across all four rates. A stent that detects a change in flow could then signal a pacemaker to adjust its pacing rate.

\section{Related work}\label{sec:related}
{\bf Smart stents.} Prior work on smart stents has focused on leveraging the stent itself as the sensor. These approaches have included magnetoelastic stents that deform with blood flow~\cite{chen2026self}, LC-resonant ``stentennas'' that pair the stent's inductance with a pressure-sensitive capacitor read by an external coil~\cite{takahata2006micromachined, chow2009toward, park2016wireless, chen2018enabling}, and stents with electrodes to detect clots~\cite{kirimi2024detection}, restenosis~\cite{hoare2022predicting}, and neural signals~\cite{oxley2016minimally}. Stents have also been designed as actuators that release drugs~\cite{son2015bioresorbable}, re-expand a narrowed vessel~\cite{ang2021nitinol}, and electrically stimulate tissue~\cite{zhang2023electronic}. In all of these systems, however, each stent operates in isolation and is interrogated by dedicated external hardware. In contrast, our work focuses on how to enable stents to communicate with each other inside the body and to be read out with commodity devices.

\noindent {\bf In-body networking.} Communication between devices inside the body has been explored to enable autonomous sensing and actuation without an external reader. It is used clinically in leadless pacemakers to synchronize cardiac pacing~\cite{bereuter2018leadless, doshi2025chronic, tjong2018modular}. SWANS~\cite{ghanim2026body} uses ionic conduction to pass triggers among injectable implants for closed-loop therapy. Ultrasound has been proposed for implantable networking platforms~\cite{santagati2013distributed, santagati2020design}, as it propagates through soft tissue with low loss, but it is sensitive to alignment. RF links suffer high tissue absorption. Our work enables in-body networking for smart stents using galvanic communication. We show how to turn the stent itself into a galvanic transceiver, and design a network stack, from the physical to link layers, that enables coordination across stents.

\noindent {\bf Capacitive communication with commodity devices.} Prior work has shown that commodity devices can communicate capacitively through the body using fingerprint sensors and touchpads~\cite{hessar2016enabling}, touchscreens~\cite{vu2012distinguishing}, and smartwatch ECG electrodes~\cite{watchlink}. Our system builds on this literature with a communication design that repurposes both the driving and sensing lines of touchscreens for communication.

\noindent {\bf Powering implants.}
Implant powering systems typically fall into three categories. \textit{First,} they can carry a battery, as in pacemakers~\cite{reynolds2016leadless}; however, batteries are large and need surgery to be replaced. \textit{Second,} they can harvest energy from the body itself via piezoelectric harvesters that convert the motion of the heart and lungs~\cite{dagdeviren2014conformal}, triboelectric nanogenerators~\cite{zheng2014vivo, ouyang2019symbiotic}, glucose fuel cells~\cite{rapoport2012glucose} and gastric-acid cells~\cite{nadeau2017prolonged}. However, these methods yield small amounts of power that vary with the patient's physiology. \textit{Third,} they can draw power from dedicated hardware outside the body. RF systems such as IVN~\cite{ma2018enabling} and ReMix~\cite{vasisht2018body} use multi-antenna transceivers to reach battery-free devices deep in tissue, while neural dust~\cite{seo2016wireless} and magnetoelectric implants~\cite{yu2022magnetoelectric} are powered and read by ultrasonic and magnetic transceivers placed against the skin.
Our work falls into the third category where we build on inductive links such as those in cochlear implants~\cite{zeng2008cochlear}. However, our design does not require an external device to be always in contact with the skin, as our stent stores enough energy from a single charging session to keep its clock running and to wake periodically to sense and communicate with other stents. Our design is also tolerant to different orientations given that it is challenging to determine the roll angle of the implants.
\section{Discussion}
\label{sec:discussion}

\noindent {\bf Live-animal studies.} Our evaluation uses phantoms, ex-vivo tissue, and animal cadavers, as the primary contribution of this paper is establishing the engineering feasibility of a networked stent architecture. We leave long-term, chronic in-vivo testing in live animals for future work.

\noindent {\bf Catheter delivery.} Our current prototype has been tested when the stent is in an expanded state. A next step is to adapt it for delivery by balloon catheter. We note that prior smart stents have attached sensor packages and chips to the body of a commercial stent~\cite{chow2009toward,chow2010fully,chen2018enabling,herbert2022fully} and can go through the crimping and balloon expansion process. As our electrodes, coils and electronics conform to the stent in a similar way, a future version of our system could be integrated into a custom chip and follow the same delivery path.

\noindent {\bf Integration with sensors, actuators, and other implants.} This work focuses on communication, networking, and powering. A natural extension is to integrate it with the sensors and actuators of prior smart stent designs~\cite{chen2018enabling, chen2026self, kirimi2024detection, hoare2022predicting, son2015bioresorbable, ang2021nitinol, zhang2023electronic}, and to evaluate the resulting system end-to-end as a closed-loop cyber-physical system. Such a network could also interoperate with other implants that communicate electrically through the body, such as leadless pacemakers and subcutaneous defibrillators~\cite{bereuter2018leadless, doshi2025chronic, tjong2018modular} and injectable bioelectronic implants~\cite{ghanim2026body}.

\clearpage
\pagebreak

\appendix
\section{Appendix}
\setcounter{figure}{0}
\setcounter{table}{0}
\renewcommand{\thefigure}{A\arabic{figure}}
\renewcommand{\thetable}{A\arabic{table}}

\subsection{Sizing the supercapacitor bank}\label{app:storage}

Our goal here is to determine the total size of our capacitance bank. The usable energy stored in a capacitor discharged from $V_{max}$ to $V_{min}$ is $E = \frac{1}{2}C(V_{max}^2 - V_{min}^2)$, where our energy requirement $E$ is 220\,mJ.

Here, $V_{max}$ and $V_{min}$ bound the operating voltage range of the capacitor bank that powers the microcontroller. We set $V_{max}$ to 3.1\,V using an overvoltage clamp placed after the bank, which prevents the capacitors from charging beyond their rated voltage. We set $V_{min}$ to 2.2\,V, the minimum input voltage of our buck regulator, which down-converts the bank voltage to 1.8\,V. Solving for $C$ yields a required capacitance of 92\,mF.

As no single off-the-shelf supercapacitor meets both our capacitance and size requirements, we instead connect nine miniature 11\,mF supercapacitors in parallel, providing a total of 99\,mF.

\subsection{Circuits}\label{app:circuits}

The MSP430FR5969 microcontroller board is timed by a 32.768\,kHz crystal. The ground planes cover only the component areas, so that they do not act as shorted turns under the coils. The two receive coils are printed in opposite corners of the board, each a 30\,$\times$\,30\,mm rectangular spiral with 7 turns. Each wireless inductor coil on the stent is rectified by a voltage doubler built from BAT43WS Schottky diodes, and charges 11\,mF CPH3225A supercapacitors and a 99\,$\mu$F ceramic bank. A TPS3839 supervisor clamps the stored voltage at 3.1\,V, and a TPS62740 regulator supplies 1.8\,V. To transmit, the microcontroller generates the DBPSK carrier as a square wave, which is filtered by a series LC filter and buffered by a TLV9061 before it drives the electrodes.

The wake-up receiver of Fig.~\ref{fig:wakeup_circuit} is built from two TS881 comparators and 1N34A germanium diodes. The comparators are powered from the stent's 1.8~V power supply ($V_{DD}$), and the rest of the circuit is passive.

\section*{Acknowledgments}
This work was supported by Institute of Information \& communications Technology Planning \& Evaluation (IITP) under Next-generation Cloud-native Cellular Network Leadership Program (IITP-2026-RS-2024-00418784) grant funded by the Korea government (MSIT).

\bibliographystyle{ACM-Reference-Format}
\bibliography{mybib}

\end{document}